\documentclass[submission,copyright,creativecommons]{eptcs}

\usepackage{microtype} 
\usepackage{iftex}

\ifpdf
  \usepackage{underscore}         
  \usepackage[T1]{fontenc}        
\else
  \usepackage{breakurl}           
\fi

\usepackage{keytheorems}
\newkeytheorem{theorem}[style=definition]
\newkeytheorem{corollary}[style=definition, sibling=theorem]
\newkeytheorem{definition}[style=definition, sibling=theorem]
\newkeytheorem{lemma}[style=definition, sibling=theorem]
\newkeytheorem{example}[style=definition, sibling=theorem]
\newkeytheorem{remark}[style=definition, sibling=theorem]

\usepackage{amsmath, amssymb,mathtools}
\DeclareMathAlphabet{\mathcal}{OMS}{cmsy}{m}{n}

\usepackage{graphicx, xspace, color, tcolorbox, subcaption}
\usepackage{enumitem, tabularray, ebproof}
\setenumerate{itemsep=0pt, topsep=3pt, leftmargin=1.5em}
\setitemize{itemsep=0pt, topsep=3pt, leftmargin=1.5em}
\usepackage{pifont}
\usepackage{dsfont}
\usepackage{cleveref}

\DeclareRobustCommand{\shortervdots}{%
  \mathrel{\vcenter{%
    \baselineskip=3pt
    \lineskiplimit=0pt
    \hbox{.}\hbox{.}\hbox{.}%
  }}%
}

\newcommand{\ag}{\ensuremath{\mathsf{Ag}}}
\renewcommand{\deg}{\delta}

\newcommand{\float}{\ensuremath{\mathsf{Float}}\xspace}
\newcommand{\fs}{\ensuremath{\mathsf{FS}}}
\newcommand{\imp}{\Ra}

\newcommand{\KB}{\mathsf{K}}

\renewcommand{\phi}{\varphi}

\newcommand{\prop}{\ensuremath{\mathsf{Prop}}\xspace}

\newcommand{\Ra}{\Rightarrow}
\newcommand{\ra}{\rightarrow}

\newcommand{\sk}{\ensuremath{\mathsf{S}}\xspace}

\newcommand{\FFFC}{\text{FEL$_{ff}$}\xspace}
\newcommand{\PFNC}{\text{FEL$_{pn}$}\xspace}
\newcommand{\PFFC}{\text{FEL$_{pf}$}\xspace}
\newcommand{\sysFFFC}{\ensuremath{\mathbf{FEL3}}\xspace}
\newcommand{\sysPFNC}{\ensuremath{\mathbf{FEL1}}\xspace}
\newcommand{\sysPFFC}{\ensuremath{\mathbf{FEL2}}\xspace}

\usepackage{tikz}
\usetikzlibrary{arrows,calc,patterns,positioning,shapes}
\usetikzlibrary{decorations.pathmorphing}
\tikzset{
modal/.style={>=stealth',shorten >=1pt,shorten <=1pt,auto,
node distance=1.5cm,semithick},
world/.style={circle,draw,minimum size=1cm,fill=gray!15},
point/.style={circle,draw,fill=black,inner sep=0.5mm},
reflexive/.style={->,in=120,out=60,loop,looseness=#1},
reflexive/.default={5},
reflexive point/.style={->,in=135,out=45,loop,looseness=#1},
reflexive point/.default={25},
coil/.style={decorate, decoration={coil,amplitude=4pt,segment length=5pt}},
snake/.style={decorate, decoration={snake}},
zigzag/.style={decorate, decoration={zigzag}},
reflexive above/.style={->,loop,in=120,out=60,looseness=#1},
reflexive above/.default={5},
reflexive below/.style={->,loop,in=240,out=300,looseness=#1},
reflexive below/.default={5},
reflexive left/.style={->,loop,in=150,out=210,looseness=#1},
reflexive left/.default={5},
reflexive right/.style={->,loop,in=30,out=330,looseness=#1},
reflexive right/.default={5},
}
\makeatletter
\tikzset{circle split part fill/.style args={#1,#2}{%
alias=tmp@name, %
postaction={%
insert path={
\Pifextra{%
\Pifpointdiff{\Pifpointanchor{\Pif@node@name}{center}}%
{\Pifpointanchor{\Pif@node@name}{east}}%
\Pifmathsetmacro\insiderad{\Pif@x}
\fill[#1] (\Pif@node@name.base) ([xshift=-\Piflinewidth]\Pif@node@name.east) arc
(0:180:\insiderad-\Piflinewidth)--cycle;
\fill[#2] (\Pif@node@name.base) ([xshift=\Piflinewidth]\Pif@node@name.west) arc
(180:360:\insiderad-\Piflinewidth)--cycle;
}}}}}
\makeatother

\title{Reasoning under Vagueness and Uncertainty: A Fuzzy Epistemic Framework%
\footnote{The first version was completed on 20 July 2026, and a revised version was finalized on 12 October 2026, which is now uploaded here.}
}
\author{
	Xiaolong Liang
	\institute{School of Philosophy\\Shanxi University\\92 Wucheng Road\\030006 Taiyuan, China}
	\email{lianghillon@gmail.com}
	\and
	Y\`{i} N. W\'{a}ng
	\institute{Institute of Concept and Reasoning\\School of Philosophy and Social Development\\Shandong University\\27 Shanda South Road, 250100 Jinan, China}
	\email{wonease@gmail.com}
}
\def\titlerunning{Propositional Dynamic Logic for Resource-Bounded Programs}
\def\authorrunning{Liang and W\'{a}ng}

\begin{document}
\maketitle
\begin{abstract}
We introduce a framework of fuzzy epistemic logics that integrates Fitting-style many-valued modal logic with recent developments in weighted epistemic logic. In this framework, the accessibility relation can be crisp or fuzzy, and is jointly determined by the similarity between states and an agent's capability to discern them. This structure enables explicit reasoning about both vagueness (the lack of sharp truth boundaries) and uncertainty (an agent's lack of knowledge regarding truth values), treating uncertainty as an induced epistemic phenomenon. Furthermore, the framework naturally generalizes fuzzy rough sets. We examine three specific variants depending on whether the accessibility relation is fuzzy and whether agent capabilities are modeled by numerical values or fuzzy sets. We present sound and complete sequent calculi for all logics.
\end{abstract}
\section{Introduction}

Fuzzy modal logic is a non-classical framework that merges the relational machinery of modal logic (states and accessibility relations) with the graded truth values of mathematical fuzzy logic, typically evaluated over the real unit interval $[0,1]$ or a complete residuated lattice. In this setting, propositions are naturally assigned fuzzy truth values relative to states. Regarding the accessibility relation used to interpret modal operators like necessity ($\Box$) and possibility ($\Diamond$), fuzzy modal logic offers a choice: one may retain a standard \emph{crisp} binary relation or generalize it to a \emph{fuzzy} binary relation.

In the first approach---combining fuzzy truth values with a crisp accessibility relation---the truth value of $\Box \phi$ can be evaluated as the minimum (or, more generally, the \emph{infimum}) truth value of $\phi$ across all accessible states. We refer to this approach as \emph{partially fuzzy}. This interpretation dates back to early developments of many-valued modal logics \cite{Segerberg1967,Thomason1978,SJLM1978,Morgan1979,Ostermann1988,Morikawa1989}.
By replacing classical bivalence with fuzzy truth values, this setting serves as a natural formal framework for modeling \emph{vagueness}, i.e., degrees of truth arising from a lack of sharp boundary definitions.

In the second approach, the truth value of $\Box \phi$ is calculated based on both the degree of accessibility between states and the truth value of $\phi$ within them. We refer to this approach as \emph{fully fuzzy}, drawing directly on Fitting-style many-valued modal logic \cite{Fitting1991,Fitting1992}.%
\footnote{Specifically, our partially and fully fuzzy modal logics correspond to Versions I and II in \cite{Fitting1991}, respectively.}
In this setting, beyond proposition-level vagueness, the framework accommodates \emph{uncertainty}---that is, an agent's lack of knowledge regarding the truth value of a proposition.

When interpreting $\Box \phi$ epistemically as ``$\phi$ is known'' and the accessibility relation as an epistemic indiscernibility or alternativeness relation (subject to appropriate frame conditions), a fuzzy modal logic becomes a \emph{fuzzy epistemic logic}. In this paper, we extend this framework by incorporating recent insights from weighted epistemic logic \cite{LW2026}, where the epistemic indiscernibility between states is explicitly induced by state similarity together with an agent's capability to discern differences between states.

We formulate three specific fuzzy epistemic logics categorized along two dimensions: (i) whether the accessibility relation is crisp or fuzzy, and (ii) whether an agent's discernibility capability---and thus state similarity---is modeled via scalar numbers or fuzzy skill sets.%
\footnote{We omit the fourth combination (a fuzzy accessibility relation with scalar numerical capabilities), as scalar capabilities naturally yield thresholded crisp accessibility rather than graded fuzzy relations.}
\begin{enumerate}[label=(\arabic*)]
\item \PFNC: A \emph{partially} fuzzy epistemic logic based on \emph{numerical} capabilities (crisp accessibility relation, numerical capability).
\item \PFFC: A \emph{partially} fuzzy epistemic logic based on \emph{fuzzy} capabilities (crisp accessibility relation, fuzzy skill sets).
\item \FFFC: A \emph{fully} fuzzy epistemic logic based on \emph{fuzzy} capabilities (fuzzy accessibility relation, fuzzy skill sets).
\end{enumerate}
Furthermore, we show that fuzzy rough sets arise as a special case of \FFFC when restricted to crisp skill sets. For all three systems, we introduce sound and complete Gentzen-style sequent calculi, where the proof systems for \PFFC and \FFFC naturally reduce to the sequent calculi for Versions I and II of Fitting-style many-valued modal logic \cite{Fitting1991,Fitting1992}, respectively.

The remainder of this paper is structured as follows. Sections~\ref{sec:pfnc}--\ref{sec:fffc} present the logics \PFNC, \PFFC, and \FFFC along with their respective sequent calculi. \cref{sec:rough} illustrates their application to fuzzy rough sets. Finally, \cref{sec:conc} concludes the paper and outlines potential directions for future work.

\section{Partially Fuzzy Epistemic Logic Based on\\Numerical Capabilities (\PFNC)}
\label{sec:pfnc}

In this section, we introduce a multi-agent partially fuzzy epistemic logic based on numerical degrees of agents' capabilities, denoted \PFNC. In this logic, propositions take graded truth values while the accessibility relation remains crisp. By convention, capability degrees are represented by scalar numbers in the real unit interval $[0, 1]$.

The signature of \PFNC is a triple $(\prop, \ag, \float)$ consisting of:
\begin{itemize}
\item \prop: a countable set of \emph{atomic propositions} (or \emph{atoms}),
\item \ag: a finite set of \emph{agents},
\item \float: a finite set of \emph{real numbers} in $[0, 1]$ (including $0$ and $1$), assumed to be sufficiently fine-grained for practical applications.
\end{itemize}
Elements of $\float$ serve a dual purpose: they represent graded truth values (discretized from $[0, 1]$) and model agents' capability levels. We enforce the structural condition $| \ag | < | \float |$ to ensure a sufficiently granular scale for assigning distinct capabilities to agents.

\subsection{Language and Semantics}

\begin{definition}[Language]
\label{def:lang}
The set of formulas of the logic \PFNC (as well as the other two logics studied in this paper) is defined by the following grammar:
\[
\phi ::= p \mid r \mid (\phi \vee \phi) \mid (\phi \wedge \phi) \mid (\phi \ra \phi) \mid \Box_a \phi
\]
where $p \in \prop$, $a \in \ag$, and $r \in \float$.
\qed
\end{definition}

The logical operators carry standard epistemic interpretations: atomic propositions ($p$), disjunction ($\vee$), conjunction ($\wedge$), implication ($\ra$), and knowledge operators ($\Box_a$), evaluated over a fuzzy semantics. Treating each scalar constant $r \in \float$ as an explicit formula generalizes the classical truth constants \emph{verum} ($\top = 1$) and \emph{falsum} ($\bot = 0$).

\begin{definition}[\PFNC Models]
An \emph{\PFNC model} (or simply \emph{model} throughout \cref{sec:pfnc}) is a quadruple $(W,E,C,V)$ where:
	\begin{itemize}
	\item $W$ is a non-empty set of states;
	\item $E : W \times W \to \float$ assigns a similarity degree to each pair of states;
	\item $C: \ag \to \float$ assigns a degree of epistemic capability to each agent;
	\item $V: W \times \prop \to \float$ is a valuation function assigning a truth value in \float to each atomic proposition at each state.
\qed
	\end{itemize}
\end{definition}

\begin{remark}[Frame Properties]
Note that we adopt a broad notion of state similarity (or \emph{alternativeness}) without imposing standard frame conditions such as positivity, symmetry, or sharp triangularity (see, e.g., \cite{DD2016}
for an overview of such criteria). While such structural constraints can be incorporated straightforwardly, we omit them here to maintain focus on the foundational proof-theoretic properties of the logic.
\end{remark}

\begin{definition}[Truth Values in \PFNC]
\label{def:tv}
Given a model $M = (W,E,C,V)$, a state $s \in W$, and a formula $\phi$, the \emph{truth value} of $\phi$ at state $s$ in $M$, denoted $V_M (s, \phi)$, is recursively defined as follows:
\[
\begin{array}{r@{\quad}c@{\quad}l}
	V_M (s, p) & = & V (s, p) \\
	V_M (s, r) & = & r \\
	V_M (s, (\psi \vee \chi) ) & = & \max (V_M (s, \psi) , V_M (s, \chi)) \\
	V_M (s, (\psi \wedge \chi) ) & = & \min (V_M (s, \psi) , V_M (s, \chi)) \\
	V_M (s, (\psi \ra \chi) ) & = & V_M (s, \psi) \imp V_M (s, \chi) \\
	V_M (s, \Box_a \psi) & = & \min \{ V_M (t, \psi) \mid t \in W \text{ and } C(a) \leq E(s, t) \}, \\
\end{array}
\]
where $\min (\emptyset)$ is set to $1$, and the residuated implication $\Ra$ is defined by:
\[
( V_M (s, \psi) \Ra V_M (s, \chi) ) =
	\left\{\begin{array}{ll}
	1,& V_M (s, \psi) \leq V_M (s, \chi), \\
	V_M (s, \chi), & \text{otherwise}. \\
	\end{array}\right.
\]
The semantic interpretations of implication and the modal knowledge operators are detailed in \cref{rem:int-imp,rem:int-box}, respectively.
\qed
\end{definition}

\begin{remark}[Interpretation of Implication]
\label{rem:int-imp}
The connective $\ra$ is interpreted via Gödel implication---the residuum of the minimum t-norm $r_1 * r_2 = \min(r_1, r_2)$. Specifically, for all $r, r_1, r_2 \in \float$, the residuum satisfies $r \leq (r_1 \Ra r_2)$ if and only if $\min(r, r_1) \leq r_2$. Equivalently, $(r_1 \Ra r_2) = \max \{ r \in \float \mid \min (r_1, r) \leq r_2 \}$, yielding $(r_1 \Ra r_2) = 1$ whenever $r_1 \leq r_2$ and $(r_1 \Ra r_2) = r_2$ otherwise.
\qed
\end{remark}

\begin{remark}[Interpretation of Knowledge Operators]
\label{rem:int-box}
In the evaluation of $\Box_a \psi$, the condition $C(a) \leq E(s,t)$ specifies that agent $a$'s capability threshold does not exceed the similarity degree between $s$ and $t$. Intuitively, this means that at state $s$, agent $a$ cannot discern state $t$ from $s$, rendering $t$ an epistemically possible alternative. This mechanism directly recovers the standard accessibility relation $R_a$ of epistemic logic, where $R_a s t$ holds iff $C(a) \leq E(s, t)$.
\qed
\end{remark}

In many-valued logics, logical consequence can be formalized in multiple ways (e.g., degree-preservation versus strict truth-preservation). Following \cite{Fitting1991}, we formalize consequence using Gentzen-style sequents and define validity over sequents rather than single formulas.

\begin{definition}[Sequents and Validity \cite{Fitting1991}]
A \emph{sequent} is an expression of the form $\Gamma \vdash \Delta$, where $\Gamma$ and $\Delta$ are finite sets of implications.%
\footnote{Following \cite{Fitting1991}, sequents are formulated over implications. This incurs no loss of generality, as every formula $\phi$ is equivalent to the implication $(1 \ra \phi)$.}

A sequent $\Gamma \vdash \Delta$ is \PFNC-\emph{valid} (or simply \emph{valid}) if and only if for every model $M = (W, E, C, V)$ and state $s \in W$, either:
\begin{itemize}
\item There exists $\phi \in \Gamma$ such that $V_M (s, \phi) < 1$, or
\item There exists $\phi \in \Delta$ such that $V_M (s, \phi) = 1$.
\end{itemize}

For readability, we adopt standard notation omissions, writing $\vdash \Delta$ when the antecedent is empty, and writing
$\phi_1, \dots, \phi_n, \Gamma_1, \dots, \Gamma_m \vdash \Delta$ for $( \{ \phi_1, \dots, \phi_n \} \cup \Gamma_1 \cup \cdots \cup \Gamma_m ) \vdash \Delta$. Similar conventions apply to the consequent of a sequent.
\qed
\end{definition}

\subsection{Sequent Calculus \sysPFNC}

We introduce a sound and complete sequent calculus for \PFNC, denoted \sysPFNC,  presented in \cref{tbl:PFNC}. This system extends the sequent calculus for many-valued modal logic (Version I) introduced in \cite{Fitting1991} to our multi-agent setting, augmented with two new axiom schemes: the Connectivity Axiom and the Capabilities Axiom.%
\footnote{We conjecture that Connectivity is redundant; however, proving its redundancy requires substantial technical space, so we retain it here for safety and clarity.}
We proceed to show that \sysPFNC is sound and complete for \PFNC.

\begin{table}
\caption{Sequent calculus \sysPFNC for \PFNC.}
\label{tbl:PFNC}
\medskip
\centering
\begin{tblr}{
	hline{1, 20} = {1pt},
	hline{18} = {dashed, 1pt},
	hline{2-7, 10, 13, 15, 17, 19} = {dashed},
	column{1} = {c},
	rows = {1.2em, m},
	rowsep = {3pt},
	row{2, 3, 5, 6, 17} = 3em,
}
Identity &
$\gamma \vdash \gamma$
\\
{Weakening\\(W)} &
$\dfrac{ \Gamma \vdash \Delta }{ \Gamma, \Gamma' \vdash \Delta, \Delta' }$
\\
Cut &
$\dfrac{ \Gamma \vdash \Delta, \gamma \qquad \gamma, \Gamma \vdash \Delta }{ \Gamma \vdash \Delta }$
\\
Transitivity (Tr) &
$\phi \ra \psi, \psi \ra \chi \vdash \phi \ra \chi$
\\
$\ra_R 1$ &
$\dfrac{ \Gamma, r_1 \ra \phi \vdash \Delta, r_1 \ra \psi \qquad \cdots \qquad \Gamma, r_n \ra \phi \vdash \Delta, r_n \ra \psi }{ \Gamma \vdash \Delta, \phi \ra \psi }$ (\ref{it:r})
\\
$\ra_R 2$ &
$\dfrac{ \Gamma, \psi \ra r_1 \vdash \Delta, \phi \ra r_1 \qquad \cdots \qquad \Gamma, \psi \ra r_n \vdash \Delta, \phi \ra r_n}{ \Gamma \vdash \Delta, \phi \ra \psi }$ (\ref{it:r})
\\
\SetCell[r=3]{m}{Axioms\\of\\Conjunction} &
$\vdash (\phi \wedge \psi) \ra \phi$
\\
& $\vdash (\phi \wedge \psi) \ra \psi$
\\
& $\chi \ra \phi, \chi \ra \psi \vdash \chi \ra (\phi \wedge \psi)$
\\
\SetCell[r=3]{m}{Axioms\\of\\Disjunction} &
$\vdash \phi \ra (\phi \vee \psi)$
\\
& $\vdash \psi \ra (\phi \vee \psi)$
\\
& $\phi \ra \chi, \psi \ra \chi \vdash (\phi \vee \psi) \ra \chi$
\\
\SetCell[r=2]{m}{Axioms\\of\\Constant} & $\vdash r_1 \ra r_2$ (if $r_1 \leq r_2$)
\\
& $r_1 \ra r_2 \vdash$ (if $r_1 > r_2$)
\\
\SetCell[r=2]{m}{Axioms\\of\\Implication} &
$( \phi \wedge \psi ) \ra \chi \vdash \phi \ra (\psi \ra \chi)$
\\
& $\phi \ra (\psi \ra \chi) \vdash ( \phi \wedge \psi ) \ra \chi$
\\
{Binary\\Necessitation} & $\dfrac{ r_1 \ra \phi_1, \dots, r_n \ra \phi_n \vdash r \ra \psi }{ r_1 \ra \Box_a \phi_1, \dots, r_n \ra \Box_a \phi_n \vdash r \ra \Box_a \psi }$
\\
{Connectivity\\(Con)} & $ \vdash \phi \ra \psi, \psi \ra \phi$
\\
Capabilities &
$
\Box_{c_1} \cdots \Box_{c_n} ( \Box_a \phi \ra \Box_b \phi ) \ra r'
\vdash
1 \ra \Box_{d_1} \cdots \Box_{d_m} ( \Box_b \psi \ra \Box_a \psi )
$
\end{tblr}
\begin{minipage}{.9\textwidth}
\smallskip
\small
\textit{Note:}
\begin{enumerate}[label=(\roman*)]
\item In the above, $\Gamma, \Gamma', \Delta, \Delta'$ are finite sets of implications, $\gamma$ is an implication,  $\phi, \phi_1, \dots, \phi_n, \psi, \chi$ are formulas, $a, b, c_1, \dots, c_n, d_1, \dots, d_m \in \ag$, $r, r', r_1, \dots, r_n \in \float$ with $r' < 1$, and $n, m \geq 0$ (allowing empty prefixes).
\item\label{it:r} In rules ($\ra_R$1) and ($\ra_R$2), $r_1, \dots, r_n$ are pairwise distinct and enumerate all elements of \float.
\end{enumerate}
\end{minipage}
\end{table}

\subsection{Soundness of \sysPFNC}

In this section, we show that \sysPFNC is sound with respect to \PFNC; that is, every axiom of \sysPFNC is \PFNC-valid, and all inference rules preserve \PFNC-validity.

We extend the notion of a \emph{binary modal model} \cite{Fitting1991} to the multi-agent setting.

\begin{definition}[B.M. Models]
A \emph{binary modal model} (\emph{b.m. model}) is a triple $(W, R, V)$, where $W$ is a non-empty set of states, $R: \ag \to \wp(W \times W)$ assigns a binary relation on $W$ to each agent, and $V: W \times \prop \to \float$ is a valuation.
\qed
\end{definition}

In a b.m.\ model $N = (W, R, V)$, truth values are evaluated as in \cref{def:tv}, except for modal operators, which are interpreted via $R(a)$: for any state $s \in W$, agent $a \in \ag$, and formula $\phi$,
\[
V_N (s, \Box_a \phi) = \min \{ V_N (t, \phi) \mid t \in W \text{ and } (s, t) \in R(a) \},
\]
where $\min (\emptyset)$ is set to $1$. Owing to the close correspondence between semantics, any \PFNC model $M$ can be translated into an equivalent b.m.\ model $N$.

\begin{definition}[Forward Translation $\tau$]
\label{def:tr-tau}
The translation $\tau$ maps each \PFNC model $M = (W, E, C, V)$ to a b.m. model $\tau(M) = (W, R, V)$, where for each $a \in \ag$ and $s, t \in W$, $(s, t) \in R(a) \iff C(a) \leq E(s, t)$.
\qed
\end{definition}

\begin{lemma}\label{lem:trans}
For every \PFNC model $M$, state $s$ in $M$, and formula $\phi$:
\[
V_M(s, \phi) = V_{\tau(M)} (s, \phi).
\]
\end{lemma}
\begin{proof}
By induction on the structure of $\phi$. Let $\tau (M) = (W, R, V)$. We consider the inductive step for $\phi = \Box_a \psi$ ($a \in \ag$):
\begin{align*}
V_M(s, \Box_a \psi) & = \min \{ V_M (t, \psi) \mid t \in W \text{ and } C(a) \leq E (s, t) \} \\
& = \min \{ V_M (t, \psi) \mid t \in W \text{ and } (s, t) \in R (a) \} \tag*{(\cref{def:tr-tau})}\\
& = \min \{ V_{\tau(M)} (t, \psi) \mid t \in W \text{ and } (s, t) \in R (a) \} \tag*{(IH)} \\
& = V_{\tau(M)}(s, \Box_a \psi).		\tag*{\qedhere}
\end{align*}
\end{proof}

\begin{theorem}[Soundness]\label{thm:sound}
\sysPFNC is sound with respect to the logic \PFNC.
\end{theorem}
\begin{proof}
The soundness of the standard axioms and inference rules adopted from \cite{Fitting1991} (i.e., all rules in \cref{tbl:PFNC} except the Connectivity and Capabilities Axioms) follows directly via \cref{lem:trans}: if an axiom or rule were falsified by some \PFNC model $M$, its translation $\tau(M)$ would falsify it in b.m.\ semantics, contradicting the soundness results in \cite{Fitting1991}.%
\footnote{Although \cite{Fitting1991} formulates semantics over general finite lattices, the finite set $\float \subset [0,1]$ under the natural order forms a finite linear lattice.}

It remains to verify the validity of Connectivity and Capabilities.

\smallskip
\noindent\emph{Connectivity:} 
Since $\float$ is linearly ordered under $\leq$, for any model $M$ and state $s \in W$, either $V_M(s, \phi) \leq V_M(s, \psi)$ or $V_M(s, \psi) \leq V_M(s, \phi)$. Consequently, $V_M(s, \phi \ra \psi) = 1$ or $V_M(s, \psi \ra \phi) = 1$, rendering $\vdash \phi \ra \psi, \psi \ra \phi$ valid.

\smallskip
\noindent\emph{Capabilities:} 
Given a model $M = (W, E, C, V)$, a state $s \in W$, and a scalar $r' \in \float$ with $r' < 1$, suppose 
$
V_M ( s, \Box_{c_1} \cdots \Box_{c_n} ( \Box_a \phi \ra \Box_b \phi ) \ra r' ) = 1.
$
By the definition of residuated implication, this implies:
\[
V_M ( s, \Box_{c_1} \cdots \Box_{c_n} ( \Box_a \phi \ra \Box_b \phi ) ) \leq V_M (s, r') = r' < 1.
\]
Unravelling the semantics inductively, there exist states $t_1, \dots, t_n \in W$ such that:
(i) $C(c_1) \leq E(s, t_1)$,
(ii) $C(c_i) \leq E(t_{i-1}, t_i)$ for all $1 < i \leq n$, and
(iii) $V_M(t_n, \Box_a \phi \ra \Box_b \phi) \neq 1$.

From (iii), it follows that $V_M(t_n, \Box_a \phi) > V_M(t_n, \Box_b \phi)$, which expands to:
\[
\begin{array}{l}
\min \{ V_M (t, \phi) \mid t \in W, C(a) {\leq} E(t_n, t) \}
>
\min \{ V_M (t, \phi) \mid t \in W, C(b) {\leq} E(t_n, t) \}.
\end{array}
\]
If $C(a) \leq C(b)$, then for every state $t$, $C(b) \leq E(t_n, t) \implies C(a) \leq E(t_n, t)$. This implies $\{ t \mid C(b) \leq E(t_n, t) \} \subseteq \{ t \mid C(a) \leq E(t_n, t) \}$, forcing the infimum over the larger set to be $\leq$ the infimum over the smaller set, a contradiction. Thus, we must have $C(a) > C(b)$.

Since $C(a) > C(b)$ is a global property of model $M$, for \emph{any} state $s' \in W$ and \emph{any} formula $\psi$, we have $\{ t \mid C(a) \leq E(s', t) \} \subseteq \{ t \mid C(b) \leq E(s', t) \}$. Hence:
\[
\begin{array}{l}
\min \{ V_M (t, \psi) \mid t \in W, C(a) {\leq} E(s', t) \}
\geq
\min \{ V_M (t, \psi) \mid t \in W, C(b) {\leq} E(s', t) \}.
\end{array}
\]
This gives $V_M(s', \Box_a \psi) \geq V_M(s', \Box_b \psi)$, so $V_M(s', \Box_b \psi \ra \Box_a \psi) = 1$ for all $s' \in W$. For any sequence of agents $d_1, \dots, d_m \in \ag$, we obtain:
\[
V_M \big( s, 1 \ra \Box_{d_1} \cdots \Box_{d_m} ( \Box_b \psi \ra \Box_a \psi ) \big) = 1,
\]
which satisfies the conclusion of the sequent and yields the required validity.
\end{proof}

\subsection{Completeness of \sysPFNC}

We now establish the completeness of \sysPFNC with respect to \PFNC, showing that every \PFNC-valid sequent is provable in \sysPFNC. The overall strategy adapts Fitting's canonical model construction \cite{Fitting1991}. Specifically, by defining a truth-preserving translation from the class of \emph{ranked} binary modal models to \PFNC models, we reduce the completeness proof for \sysPFNC to canonical model techniques over ranked structures.

\begin{definition}[Ranked B.M. Models]
A b.m. model $N = (W, R, V)$ is \emph{ranked} if the set $\{ R(a) \mid a \in \ag \}$ is linearly ordered by set inclusion; that is, for all $a, b \in \ag$, either $R(a) \subseteq R(b)$ or $R(b) \subseteq R(a)$.
\qed
\end{definition}

\begin{lemma}[Backward Translation]\label{lem:back}
For every ranked b.m. model $N = (W, R, V)$, there exists a \PFNC model $M = (W, E, C, V)$ such that:
\begin{enumerate}
\item For all $a \in \ag$ and $s, t \in W$, $C (a) \leq E (s, t) \iff (s, t) \in R(a)$;
\item For all $s \in W$ and all formulas $\phi$, $V_{N} (s, \phi) = V_M (s, \phi)$.
\end{enumerate}
\end{lemma}
\begin{proof}
1. Assume that $N = (W, R, V)$ is a ranked b.m. model. It follows that $\{ R(a) \mid a \in \ag \}$ forms a linear order, and by the assumption that $|\ag| < |\float|$, there exists a mapping $f: \ag \to ( \float \setminus \{ 0 \} )$ such that for each $a, b \in \ag$, $f(a) \geq f(b) \iff R(a) \subseteq R(b)$.

Define $E : W \times W \to \float$ and $C : \ag \to \float$ as follows:
\begin{itemize}
\item For all $s, t \in W$, $E (s, t) = \max \{ f (b) \mid (s, t) \in R (b) \}$ with the convention that $\max (\emptyset) = 0$;
\item For all $a \in \ag$, $C (a) = f(a)$.
\end{itemize}

Now, for all $a \in \ag$ and $s, t \in W$:
\[
\begin{array}[b]{lll}
C (a) \leq E (s, t) & \iff & f(a) \leq \max \{ f(b) \mid (s, t) \in R(b) \} \\
& \iff & \text{there exists } b \in \ag \text{ such that } (s, t) \in R(b) \text{ and } f(a) \leq f(b) \\
& \iff & \text{there exists } b \in \ag \text{ such that } (s, t) \in R(b) \text{ and } R(b) \subseteq R(a) \\
& \iff & (s, t) \in R(a) . \\
\end{array}
\]

2. Statement 2 can be proved in a manner similar to \cref{lem:trans}.
\end{proof}

\subsubsection{(Maximal) Consistency}

Given sets $\Gamma$ and $\Delta$ of implications, $\Gamma$ is \emph{$\Delta$-inconsistent} if $\Gamma_0 \vdash \Delta_0$ is provable in \sysPFNC for some finite subsets $\Gamma_0 \subseteq \Gamma$ and $\Delta_0 \subseteq \Delta$; otherwise, $\Gamma$ is \emph{$\Delta$-consistent}.
$\Gamma$ is \emph{maximal $\Delta$-consistent} if it is $\Delta$-consistent and has no proper $\Delta$-consistent extension.
When $\Delta = \emptyset$, we simply say that $\Gamma$ is \emph{inconsistent}, \emph{consistent}, and \emph{maximal consistent}, respectively.

We now record several proof-theoretic lemmas concerning consistency that will be essential for constructing maximal consistent sets.

\begin{lemma}\label{prop:consist}
Let $\Gamma$ and $\Delta$ be sets of implications. If $\Gamma$ is $\Delta$-consistent, then $\Gamma \cup \Delta^{-1}$ is $\Delta$-consistent, where $ \Delta^{-1} = \{ (\phi \ra \psi) \mid (\psi \ra \phi) \in \Delta \} $.
\end{lemma}
\begin{proof}
Assume that $\Gamma$ is $\Delta$-consistent. We need to show that $\Gamma \cup \Delta^{-1}$ is $\Delta$-consistent. Suppose not, then there exist finite subsets $\Gamma_0 \subseteq \Gamma$, $\Delta_0 \subseteq \Delta$, $\Delta_1 \subseteq \Delta$, and a proof of $\Gamma_0, (\Delta_0)^{-1} \vdash \Delta_1$. Assume that $\Delta_2 = \Delta_0 \cup \Delta_1 = \{ (\phi_1 \ra \psi_1) , \dots, (\phi_n \ra \psi_n) \}$, and then $(\Delta_2)^{-1} = \{ (\psi_1 \ra \phi_1) , \dots, (\psi_n \ra \phi_n) \}$. Carry out the following deduction:
\[
\begin{prooftree}[separation=7pt]
\small
\hypo{\vdots}
\infer0 [Con] { &\vdash \psi_1 {\ra} \phi_1, \phi_1 {\ra} \psi_1}
\infer1 [W] {\Gamma_0, \psi_2 {\ra} \phi_2, \dots, \psi_n {\ra} \phi_n &\vdash \Delta_2, \psi_1 {\ra} \phi_1}
\hypo { \Gamma_0, (\Delta_0)^{-1} &\vdash \Delta_1 }
\infer1 [W]  { \Gamma_0, \psi_1 {\ra} \phi_1, \dots, \psi_n {\ra} \phi_n &\vdash \Delta_2 }
\infer2 [Cut] { \Gamma_0, \psi_2 {\ra} \phi_2, \dots, \psi_n {\ra} \phi_n &\vdash \Delta_2 }
\infer2 {\shortervdots}
\infer1 [Cut] { \Gamma_0 &\vdash \Delta_2 }
\end{prooftree}
\]
We obtain $\Gamma_0 \vdash \Delta_2$, contradicting the assumption that $\Gamma$ is $\Delta$-consistent.
\end{proof}

\begin{lemma}\label{prop:lin-imp}
For all sets $\Gamma$ and $\Delta$ of implications and all implications $(\phi \ra \psi)$, if $\Gamma$ is $\Delta$-consistent, then either $\Gamma \cup \{ \phi \ra \psi \}$ or $\Gamma \cup \{ \psi \ra \phi \}$ is $\Delta$-consistent.
\end{lemma}
\begin{proof}
Suppose towards a contradiction that both $\Gamma \cup \{ \phi \ra \psi \}$ and $\Gamma \cup \{ \psi \ra \phi \}$ are $\Delta$-inconsistent. Then there exist finite subsets $\Gamma_0 \subseteq \Gamma$ and $\Delta_0 \subseteq \Delta$ such that both $\Gamma_0, \phi \ra \psi \vdash \Delta_0$ and $\Gamma_0, \psi \ra \phi \vdash \Delta_0$ are deducible.
\[
\begin{prooftree}
\small
\infer0 [Con] { &\vdash \phi \ra \psi, \psi \ra \phi }
\infer1 [W] { \Gamma_0 &\vdash \Delta_0, \phi \ra \psi, \psi \ra \phi }
\hypo { \Gamma_0, \phi \ra \psi &\vdash \Delta_0 }
\infer1 [W] { \Gamma_0, \phi \ra \psi &\vdash \Delta_0, \psi \ra \phi }
\infer2 [Cut] { \Gamma_0 \vdash \Delta_0, \psi \ra \phi }
\hypo { \Gamma_0, \psi \ra \phi \vdash \Delta_0 }
\infer2 [Cut] { \Gamma_0 \vdash \Delta_0 }
\end{prooftree}
\]
Therefore $\Gamma_0 \vdash \Delta_0$, contradicting the assumption that $\Gamma$ is $\Delta$-consistent.
\end{proof}

\begin{lemma}
\label{lem:ue-Delta}
For every maximal $\Delta$-consistent set $\Gamma$ of implications and every formula $\phi$, there exists a unique scalar $r \in \float$ such that $\{ \phi \ra r, r \ra \phi \} \subseteq \Gamma$.
\end{lemma}
\begin{proof}
\textbf{(Existence)}
Suppose towards a contradiction that no such scalar exists. Then for every $r \in \float$, either $(\phi \ra r) \notin \Gamma$ or $(r \ra \phi) \notin \Gamma$.

Observe that for all $r, r' \in \float$ with $r \leq r'$, if $(r' \ra \phi) \in \Gamma$, then $(r \ra \phi) \in \Gamma$ (by Transitivity, Constant, and the maximal $\Delta$-consistency of $\Gamma$). Similarly, if $(\phi \ra r) \in \Gamma$, then $(\phi \ra r') \in \Gamma$.
Since $\vdash \phi \ra 1$ is provable by rule $(\ra_R 1)$ and Constant, it holds that $(\phi \ra 1) \in \Gamma$. If $(1 \ra \phi) \in \Gamma$, then $r = 1$ would satisfy $\{ \phi \ra 1, 1 \ra \phi \} \subseteq \Gamma$, contradicting our assumption; hence $(1 \ra \phi) \notin \Gamma$.
Since $\float$ is finite and linearly ordered, there exists a unique $r_1 \in \float$ such that $(r' \ra \phi) \in \Gamma$ iff $r' < r_1$. Symmetrically, there exists a unique $r_2 \in \float$ such that $(\phi \ra r') \in \Gamma$ iff $r' > r_2$.

Since $\Gamma$ is maximal $\Delta$-consistent, $\Gamma \cup \{ r' \ra \phi \}$ is $\Delta$-inconsistent for every $r' \geq r_1$. By \cref{prop:lin-imp}, $\Gamma \cup \{ \phi \ra r' \}$ is $\Delta$-consistent for every $r' \geq r_1$. Since $\Gamma$ is maximal, $(\phi \ra r') \in \Gamma$ for every $r' \geq r_1$. Symmetrically, $( r' \ra \phi ) \in \Gamma$ holds for every $r' \leq r_2$.

In particular, $(\phi \ra r_1) \in \Gamma$ and $(r_2 \ra \phi) \in \Gamma$. By Transitivity, $(r_2 \ra r_1) \in \Gamma$. Since $r_2 \ra r_1 \vdash \emptyset$ whenever $r_2 > r_1$ (by Constant), the $\Delta$-consistency of $\Gamma$ entails $r_2 \leq r_1$.

Furthermore, we must have $r_2 \neq r_1$. Indeed, if $r_1 = r_2$, then $\{ \phi \ra r_1, r_1 \ra \phi \} \subseteq \Gamma$, contradicting the assumption that no such scalar exists. Hence, $r_2 < r_1$.
Moreover, there is no $r_3 \in \float$ such that $r_2 < r_3 < r_1$; otherwise, both $(\phi \ra r_3) \in \Gamma$ (since $r_3 > r_2$) and $(r_3 \ra \phi) \in \Gamma$ (since $r_3 < r_1$) would hold, again yielding a contradiction.
Consequently, the subsets $\{ r \in \float \mid r \leq r_2 \}$ and $\{ r \in \float \mid r \geq r_1 \}$ partition $\float$. In particular, for every $r_3 \in \float$, if $r_3 < r_1$ then $r_3 \leq r_2$.

Next, we show that for every $r_3 \in \float$, $r_3 \ra \phi \vdash r_3 \ra r_2, r_1 \ra \phi$ is deducible:
\begin{itemize}
\item Case $r_3 \geq r_1$:
\[
\begin{prooftree}
\small
\infer0 [Constant] { &\vdash r_1 \ra r_3 }
\infer1 [W] { r_3 \ra \phi &\vdash r_1 \ra r_3, r_1 \ra \phi }

\infer0 [Tr] { r_1 \ra r_3, r_3 \ra \phi &\vdash r_1 \ra \phi }
\infer2 [Cut] { r_3 \ra \phi &\vdash r_1 \ra \phi }
\infer1 [W] { r_3 \ra \phi &\vdash r_3 \ra r_2, r_1 \ra \phi }
\end{prooftree}
\]

\item Case $r_3 < r_1$: Since $r_3 < r_1$ implies $r_3 \leq r_2$, we have:
\[
\begin{prooftree}
\small
\infer0 [Constant] { &\vdash r_3 \ra r_2 }
\infer1 [W] { r_3 \ra \phi &\vdash r_3 \ra r_2, r_1 \ra \phi }
\end{prooftree}
\]
\end{itemize}
Let $\{ r'_1, \dots, r'_n \}$ be an enumeration of $\float$. Applying rule $(\ra_R 1)$, we obtain:
\[
\begin{prooftree}
\small
\hypo {  r'_1 \ra \phi \vdash r'_1 \ra r_2, r_1 \ra \phi \quad \cdots \quad  r'_n \ra \phi \vdash r'_n \ra r_2, r_1 \ra \phi }
\infer1 [$\ra_R 1$] { \vdash \phi \ra r_2, r_1 \ra \phi }
\end{prooftree}
\]
Since both $\Gamma \cup \{ r_1 \ra \phi \}$ and $\Gamma \cup \{ \phi \ra r_2 \}$ are $\Delta$-inconsistent, there exist finite subsets $\Gamma_0, \Gamma_1 \subseteq \Gamma$ and $\Delta_0, \Delta_1 \subseteq \Delta$ such that $\Gamma_0, r_1 \ra \phi \vdash \Delta_0$ and $\Gamma_1, \phi \ra r_2 \vdash \Delta_1$. Setting $\Gamma_2 = \Gamma_0 \cup \Gamma_1$ and $\Delta_2 = \Delta_0 \cup \Delta_1$, we derive:
\[
\begin{prooftree}
\small
\hypo { & \vdash \phi \ra r_2, r_1 \ra \phi }
\infer1 [W] { \Gamma_2 & \vdash \phi \ra r_2, r_1 \ra \phi, \Delta_2 }

\hypo {\Gamma_0, r_1 \ra \phi & \vdash \Delta_0}
\infer1 [W] { \Gamma_2, r_1 \ra \phi &\vdash \phi \ra r_2, \Delta_2 }
\infer2 [Cut] {\Gamma_2 &\vdash \phi \ra r_2, \Delta_2}

\hypo {\Gamma_1, \phi \ra r_2 & \vdash \Delta_1}
\infer1 [W] {\Gamma_2, \phi \ra r_2 & \vdash \Delta_2}
\infer2 [Cut] {\Gamma_2 &\vdash \Delta_2}
\end{prooftree}
\]
Hence $\Gamma_2 \vdash \Delta_2$, which contradicts the $\Delta$-consistency of $\Gamma$.

\textbf{(Uniqueness)}
Suppose towards a contradiction that there exist distinct scalars $r_1, r_2 \in \float$ such that $\{ \phi \ra r_1, r_1 \ra \phi, \phi \ra r_2, r_2 \ra \phi \} \subseteq \Gamma$. Without loss of generality, assume $r_1 < r_2$. Since $r_2 \ra \phi \in \Gamma$ and $\phi \ra r_1 \in \Gamma$, by Transitivity, $r_2 \ra r_1 \in \Gamma$. But since $r_2 > r_1$, the Constant axiom yields $r_2 \ra r_1 \vdash \emptyset$. Hence $\Gamma \vdash \emptyset$ by Weakening, which contradicts the $\Delta$-consistency of $\Gamma$ (as $\emptyset \subseteq \Delta$).
\end{proof}

\begin{lemma}[Canonical Truth Values of Implications]
\label{lem:can}
Let $\Gamma$ be a maximal consistent set of implications. For every implication $(\phi \ra \psi)$,\ $(\phi \ra \psi) \in \Gamma \iff r_1 \leq r_2$, where $r_1, r_2 \in \float$ are the unique scalars such that $\{\phi \ra r_1, r_1 \ra \phi\} \subseteq \Gamma$ and $\{\psi \ra r_2, r_2 \ra \psi\} \subseteq \Gamma$, respectively (cf.~\cref{lem:ue-Delta}).
\end{lemma}
\begin{proof}
($\Rightarrow$) Suppose $(\phi \ra \psi) \in \Gamma$ and, towards a contradiction, that $r_1 > r_2$. Because $r_1 > r_2$, the Constant axiom gives $r_1 \ra r_2 \vdash \emptyset$. By Transitivity,  $\Gamma \vdash r_1 \ra r_2$, contradicting the consistency of $\Gamma$. Thus, $r_1 \leq r_2$.
($\Leftarrow$) Suppose $r_1 \leq r_2$. By Constant, $\vdash r_1 \ra r_2$, so $(r_1 \ra r_2) \in \Gamma$. By Transitivity, $( \phi \ra \psi ) \in \Gamma$.
\end{proof}

\begin{lemma}[Coherence of Maximal Consistency]
\label{lem:mcs}
Let $\Gamma$ and $\Delta$ be sets of implications. If $\Gamma$ is maximal $\Delta$-consistent, then $\Gamma$ is maximal consistent.
\end{lemma}
\begin{proof}
Since $\Gamma$ is $\Delta$-consistent and $\emptyset \subseteq \Delta$, $\Gamma$ is consistent. To prove maximality, it suffices to show that for every implication $(\phi \ra \psi)$, if $(\phi \ra \psi) \notin \Gamma$, then $\Gamma \cup \{ \phi \ra \psi \}$ is inconsistent.

Suppose $(\phi \ra \psi) \notin \Gamma$. Since $\Gamma$ is maximal $\Delta$-consistent, by \cref{lem:ue-Delta} there exist unique scalars $r_1, r_2 \in \float$ such that $\{ r_1 \ra \phi, \phi \ra r_1 \} \subseteq \Gamma$ and $\{ r_2 \ra \psi, \psi \ra r_2 \} \subseteq \Gamma$.
We claim that $r_1 > r_2$. Suppose for contradiction that $r_1 \leq r_2$. Then $\vdash r_1 \ra r_2$ by the Constant axiom, so $(r_1 \ra r_2) \in \Gamma$. Since $\phi \ra r_1 \in \Gamma$ and $r_2 \ra \psi \in \Gamma$, Transitivity yields $(\phi \ra \psi) \in \Gamma$, contradicting the assumption that $(\phi \ra \psi) \notin \Gamma$. Hence, $r_1 > r_2$.

Since $r_1 > r_2$, the Constant axiom yields $r_1 \ra r_2 \vdash \emptyset$. Furthermore, since $r_1 \ra \phi \in \Gamma$ and $\psi \ra r_2 \in \Gamma$, Transitivity gives $r_1 \ra \phi, \phi \ra \psi, \psi \ra r_2 \vdash r_1 \ra r_2$, which entails $\Gamma \cup \{ \phi \ra \psi \} \vdash r_1 \ra r_2$. Applying Cut with $r_1 \ra r_2 \vdash \emptyset$, we obtain $\Gamma \cup \{ \phi \ra \psi \} \vdash \emptyset$. Therefore, $\Gamma \cup \{ \phi \ra \psi \}$ is inconsistent, completing the proof.
\end{proof}

\subsubsection{Canonical B.M. Models}

For any maximal consistent set $\Gamma$ of implications and any formula $\phi$, we define the \emph{canonical truth value} of $\phi$ in $\Gamma$, denoted $V_0 ( \Gamma, \phi )$, as the unique scalar $r \in \float$ such that $\{ \phi \ra r, r \ra \phi \} \subseteq \Gamma$ (\cref{lem:ue-Delta} ensures its existence and uniqueness).

The \emph{canonical b.m. model} $N^c = (W^c, R^c, V^c)$ is defined as follows:
\begin{itemize}
\item $W^c$ is the set of all maximal consistent sets of implications;

\item For all $\Gamma, \Delta \in W^c$, $a \in \ag$,
$(\Gamma, \Delta) \in R^c (a)$ iff for all formulas $\phi$, $V_0 ( \Gamma, \Box_a \phi ) \leq V_0 ( \Delta, \phi )$;
\item For all $\Gamma \in W^c$ and $p \in \prop$, $V^c (\Gamma, p) = V_0 (\Gamma, p)$.
\end{itemize}
One can readily verify that $N^c$ is a well-defined b.m. model.

Recall that for a b.m. model $N = (W, R, V)$ and a state $s \in W$, the \emph{$s$-generated submodel} $N' = (W', R', V')$ is the restriction of $N$ to the smallest set $W' \subseteq W$ containing $s$ that is closed under $\bigcup_{a \in \ag} R(a)$.

\begin{lemma}[Submodel Invariance]
\label{lem:submodel}
Let $N = (W, R, V)$ be a b.m. model, $s \in W$, and $N' = (W', R', V')$ be the $s$-generated submodel of $N$. Then for every $s' \in W'$ and every formula $\phi$, $V_{N'}(s', \phi) = V_N(s', \phi)$.
\end{lemma}
\begin{proof}
By induction on $\phi$, we only show the case $\phi = \Box_a \psi$:
\begin{align*}
V_{N'} (s', \Box_a \psi) & = \min \{ V_{N'} (x, \psi) \mid x \in W' \text{ and } (s', x) \in R'(a) \} \\
& = \min \{ V_{N'} (x, \psi) \mid x \in W \text{ and } (s', x) \in R(a) \} \\
& = \min \{ V_N (x, \psi) \mid x \in W \text{ and } (s', x) \in R(a) \}  \tag*{(by IH)} \\
& = V_N(s', \Box_a \psi). 		\tag*{\qedhere}
\end{align*}
\end{proof}

\begin{lemma}[Canonicity]
\label{lem:linear}
For every $\Gamma \in W^c$, the $\Gamma$-generated submodel of $N^c$ is a ranked b.m. model. 
\end{lemma}
\begin{proof}
Let $N = (W, R, V)$ be the $\Gamma$-generated submodel of $N^c$. Suppose that there exist $a, b \in \ag$ such that $R(a) \not \subseteq R(b)$ and $R(b) \not \subseteq R(a)$. Then there exist $\Phi, \Phi', \Psi, \Psi' \in W$ such that $(\Phi, \Phi') \in R(a) \setminus R(b)$ and $(\Psi, \Psi') \in R(b) \setminus R(a)$.

From $(\Phi, \Phi') \in R(a)$, it follows that $V_0 ( \Phi, \Box_a \phi ) \leq V_0 ( \Phi', \phi )$ for all formulas $\phi$. But from $(\Phi, \Phi') \notin R(b)$, there exists a formula $\psi$ such that $V_0 ( \Phi, \Box_b \psi ) > V_0 ( \Phi', \psi )$. Hence $V_0 ( \Phi, \Box_b \psi ) > V_0 ( \Phi', \psi ) \geq V_0 ( \Phi, \Box_a \psi )$. So there exists $r \in \float$ such that $r < 1$ and $V_0 \big( \Phi, (\Box_b \psi \ra \Box_a \psi) \big) = r$ .

Since $\Phi \in W$, there exist $\Gamma_0, \dots, \Gamma_n \in W$ and $c_1, \dots, c_n$ such that $\Gamma_0 = \Gamma$, $\Gamma_n = \Phi$ and $(\Gamma_{i-1}, \Gamma_i ) \in R (c_i)$ for each $1 \leq i \leq n$. Thus,
$
V_0 ( \Gamma, \Box_{c_1} \cdots \Box_{c_n} (\Box_b \psi \ra \Box_a \psi) ) \leq r.
$
Hence $( \Box_{c_1} \cdots \Box_{c_n} (\Box_b \psi \ra \Box_a \psi) \ra r )$ is in $\Gamma$. By the Capabilities Axiom, for each $d_1, \dots, d_m$ and formula $\chi$, $( 1 \ra \Box_{d_1} \cdots \Box_{d_m} (\Box_a \chi \ra \Box_b \chi) )$ is in $\Gamma$. Thus for all $\Delta \in W$ and formulas $\chi$, it holds that $V_0 ( \Delta, (\Box_a \chi \ra \Box_b \chi) ) = 1$.

Similarly, by $(\Psi, \Psi') \in R(b) \setminus R(a)$, we conclude that for every $\Delta \in W$ and formula $\chi$, it holds that $V_0 ( \Delta, (\Box_b \chi \ra \Box_a \chi) ) = 1$. In particular, $V_0 ( \Phi, (\Box_b \psi \ra \Box_a \psi) ) = 1$, leading to a contradiction.
\end{proof}

\begin{lemma}[Truth]\label{lem:truth}
For all $\Gamma \in W^c$ and all formulas $\phi$, 
$V_{N^c} (\Gamma, \phi) = V_0 (\Gamma, \phi).$
\end{lemma}
\begin{proof}
We proceed by structural induction on $\phi$. We focus on the modal case $\phi = \Box_a \psi$ and omit the other cases.

\noindent (1) Proof of $ V_{N^c} (\Gamma, \Box_a \psi) \leq V_0 (\Gamma, \Box_a \psi) $:

Suppose towards a contradiction that $ V_{N^c} (\Gamma, \Box_a \psi) > V_0 (\Gamma, \Box_a \psi) $. For every formula $\chi$,  we write $r_\chi$ for $V_0 (\Gamma, \Box_a \chi )$. Let $\Delta = \{ (r_\chi \ra \chi) \mid \chi \text{ is a formula} \}$.

We first show that $\Delta$ is $\{ r \ra \psi \}$-consistent where $r = V_{N^c}(\Gamma, \Box_a \psi)$. Suppose not, then there are $\chi_1, \dots, \chi_n$ such that
$
r_{\chi_1} \ra \chi_1, \dots, r_{\chi_n} \ra \chi_n \vdash r \ra \psi
$
is deducible. Applying the rule of Binary Necessitation, we deduce 
$
r_{\chi_1} \ra \Box_a \chi_1, \dots, r_{\chi_n} \ra \Box_a \chi_n \vdash r \ra \Box_a \psi.
$
By definition of $V_0$, $r_{\chi_i} = V_0(\Gamma, \Box_a \chi_i)$ yields $(r_{\chi_i} \ra \Box_a \chi_i) \in \Gamma$ for each $1 \leq i \leq n$. Since $\Gamma$ is deductively closed, $(r \ra \Box_a \psi) \in \Gamma$. Furthermore, since $r_\psi = V_0(\Gamma, \Box_a \psi)$, we have $(\Box_a \psi \ra r_\psi) \in \Gamma$. By Transitivity, $(r \ra r_\psi) \in \Gamma$. If $r > r_\psi$, then by the Constant axiom, $r \ra r_\psi \vdash \emptyset$, whence $\Gamma \vdash \emptyset$, contradicting the consistency of $\Gamma$. Thus, $r \leq r_\psi = V_0(\Gamma, \Box_a \psi)$, which contradicts our initial assumption that $r = V_{N^c}(\Gamma, \Box_a \psi) > V_0(\Gamma, \Box_a \psi)$.

Therefore, $\Delta$ is $\{ r \ra \psi \}$-consistent. By \cref{prop:lin-imp}, $\Delta$ can be extended to a maximal $\{ r \ra \psi \}$-consistent set $\Delta^+$ of implications via a Lindenbaum-style argument. By \cref{lem:mcs}, $\Delta^+$ is maximal consistent, and hence $\Delta^+ \in W^c$.

Note that $V_0 (\Gamma, \Box_a \chi) = r_\chi \leq V_0 (\Delta^+, \chi)$ for all $\chi$. So $(\Gamma, \Delta^+) \in R^c(a)$. But:
\begin{align*}
V_{N^c}(\Gamma, \Box_a \psi) & = \min \{ V_{N^c} (\Gamma', \psi) \mid \Gamma' \in W^c \text{ and } (\Gamma, \Gamma') \in R^c (a) \} \\
& = \min \{ V_0 (\Gamma', \psi) \mid \Gamma' \in W^c \text{ and } (\Gamma, \Gamma') \in R^c(a) \}  \tag{by IH} \\
& \leq V_0 (\Delta^+, \psi)  < r  = V_{N^c}(\Gamma, \Box_a \psi), \tag{\dag} 
\end{align*}
leading to a contradiction. For step (\dag), the strict inequality holds because $\Delta^+$ is $\{ r \ra \psi \}$-consistent, and ``$\leq$'' holds since $(\Gamma, \Delta^+) \in R^c (a)$.

(2) Proof of $ V_{N^c}(\Gamma, \Box_a \psi) \geq V_0 (\Gamma, \Box_a \psi) $:
\begin{align*}
V_{N^c}(\Gamma, \Box_a \psi) & = \min \{ V_{N^c} (\Gamma', \psi) \mid \Gamma' \in W^c \text{ and } (\Gamma, \Gamma') \in R^c (a) \} \\
& = \min \{ V_0 (\Gamma', \psi) \mid \Gamma' \in W^c \text{ and } (\Gamma, \Gamma') \in R^c(a) \}  \tag{by IH} \\
& \geq V_0 (\Gamma, \Box_a \psi).
\end{align*}
In the last step, ``$\geq$'' holds since $V_0 ( \Gamma', \phi ) \geq V_0 ( \Gamma, \Box_a \phi ) $ for all $(\Gamma, \Gamma') \in R^c (a)$ (by the definition of $R^c$).
\end{proof}

\begin{theorem}[Completeness]\label{thm:complete}
The sequent calculus \sysPFNC is complete with respect to \PFNC; that is, every \PFNC-valid sequent is provable in \sysPFNC.
\end{theorem}
\begin{proof}
It suffices to show that if a sequent $\Gamma \vdash \Delta$ is valid, then it is provable in \sysPFNC.

Suppose towards a contradiction that $\Gamma \vdash \Delta$ is not provable in \sysPFNC. Then $\Gamma$ is $\Delta$-consistent. By \cref{prop:consist}, $\Gamma \cup \Delta^{-1}$ is $\Delta$-consistent. By \cref{prop:lin-imp}, $\Gamma \cup \Delta^{-1}$ can be extended to a maximal $\Delta$-consistent set $\Theta$ of implications via a Lindenbaum-style construction. Consequently, $\Gamma \subseteq \Theta$ and $\Theta \cap \Delta = \emptyset$. By \cref{lem:mcs}, $\Theta$ is also maximal consistent.

Let $N = (W, R, V)$ be the $\Theta$-generated submodel of the canonical b.m. model $N^c$. By \cref{lem:can} and the Truth Lemma~\ref{lem:truth}, for every implication $(\phi \ra \psi)$, it holds that $V_{N^c} (\Theta, (\phi \ra \psi)) = 1$ iff $(\phi \ra \psi) \in \Theta$. Hence $V_{N^c}(\Theta, (\phi \ra \psi)) = 1$ for each $(\phi \ra \psi) \in \Gamma$ (since $\Gamma \subseteq \Theta$) and $V_{N^c}(\Theta, \phi \ra \psi) \neq 1$ for each $(\phi \ra \psi) \in \Delta$ (since $\Theta \cap \Delta = \emptyset$).
By Submodel Invariance (\cref{lem:submodel}), $V_N(\Theta, (\phi \ra \psi)) = 1$ for each $(\phi \ra \psi) \in \Gamma$ and $V_N(\Theta, \phi \ra \psi) \neq 1$ for each $(\phi \ra \psi) \in \Delta$. Moreover, by Canonicity (\cref{lem:linear}), $N$ is a ranked b.m. model. Hence, by Backward Translation (\cref{lem:back}), there exists a \PFNC model $M$ such that $V_M (\Theta, (\phi \ra \psi)) = 1$ for each $(\phi \ra \psi) \in \Gamma$ and $V_M(\Theta, \phi \ra \psi) \neq 1$ for each $(\phi \ra \psi) \in \Delta$.
Thus, the model $M$ at state $\Theta$ falsifies the sequent $\Gamma \vdash \Delta$, which contradicts the assumption that the sequent $\Gamma \vdash \Delta$ is \PFNC-valid.
\end{proof}

\section{Partially Fuzzy Epistemic Logic Based on Fuzzy Capabilities (\PFFC)}
\label{sec:pffc}

In this section, we introduce \PFFC, a partially fuzzy epistemic logic where agents' capabilities and state similarities are modeled via fuzzy skill sets rather than single numerical values.

The signature of \PFFC is a quadruple $(\prop, \ag, \float, \sk)$, where the first three components are identical to those of \PFNC, and:
\begin{itemize}
\item \sk: a finite set of abstract epistemic skills.
\end{itemize}
Analogous to \PFNC, we assume $|\ag| < |\sk|$. We denote by $\fs = \float^{\sk}$ the set of all fuzzy sets on $\sk$ whose membership degrees lie in $\float$.

The language of \PFFC is identical to that of \PFNC (\cref{def:lang}).

\begin{definition}[\PFFC Models]
\label{def:pffc-model}
An \PFFC \emph{model} is a quadruple $(W,E,C,V)$ where:
\begin{itemize}
	\item $W$ is a non-empty set of states;
	\item $E : W \times W \to \fs$ is an edge function assigning a fuzzy skill set to each pair of states, representing state similarity across different epistemic skills;
	\item $C: \ag \to \fs$ is a capability function assigning a fuzzy skill set to each agent, representing capability levels across epistemic skills;
	\item $V: W \times \prop \to \float$ is a valuation function assigning a truth value in \float to each atomic proposition at each state.
\qed
\end{itemize}
\end{definition}

\begin{definition}[Truth Values in \PFFC]
\label{def:tv-pffc}
Given a model $M = (W,E,C,V)$, a state $s \in W$, and a formula $\phi$, the \emph{truth value} of $\phi$ at state $s$ in $M$, denoted $V_M (s, \phi)$, is defined as in \cref{def:tv} for atomic propositions, constants, and boolean connectives. For knowledge operators (where $\min (\emptyset)$ is set to $1$):
\[
\begin{array}{r@{\quad}c@{\quad}l}
V_M (s, \Box_a \psi) & = & \min \{ V_M (t, \psi) \mid t \in W \text{ and } C(a) \subseteq E(s, t) \}, \\
\end{array}
\]
where $C(a) \subseteq E(s, t)$ holds if and only if $C(a)(x) \le E(s, t)(x)$ for all $x \in \sk$.
\qed
\end{definition}

\subsection{Sequent Calculus \sysPFFC}
The sequent calculus \sysPFFC is obtained by removing the Connectivity Axioms and the Capabilities Axiom from \sysPFNC (cf.~\cref{tbl:PFNC}). Thus, \sysPFFC represents a minimal adaptation of the sequent calculus for Version I many-valued modal logic \cite{Fitting1991}, differing primarily in explicit float constants in place of elements from a general finite lattice.

\begin{lemma}[Forward and Backward Translations]
\label{lem:trans-v1p}
The following hold:
\begin{enumerate}
\item For every model $M = (W, E, C, V)$, there exists a b.m. model $N = (W, R, V)$ such that for all $s \in W$ and formulas $\phi$, $V_M (s, \phi) = V_N (s, \phi)$;
\item For every b.m. model $N = (W, R, V)$, there exists a model $M = (W, E, C, V)$ such that for all $s \in W$ and formulas $\phi$, $V_N (s, \phi) = V_M (s, \phi)$.
\end{enumerate}
\end{lemma}
\begin{proof}

1. Given $M = (W, E, C, V)$, define a b.m. model $N = (W, R, V)$ by setting $R(a) = \{ (s, t) \in W \times W \mid C(a) \subseteq E(s, t) \}$ for each $a \in \ag$. By induction on $\phi$, it follows that $V_M (s, \phi) = V_N (s, \phi)$ for all $s \in W$.

2. Since $| \ag | < | \sk |$, there exists an injection $g : \ag \to \sk$. Given a b.m. model $N = (W, R, V)$, construct $M = (W, E, C, V)$ as follows:
\begin{itemize}
\item For each $a \in \ag$ and $x \in \sk$,\quad
$
C(a)( x ) = \left\{
\begin{array}{l@{\quad}l}
1, & \text{if } x = g(a),\\
0, & \text{otherwise}.
\end{array}
\right.
$

\item For all $s, t \in W$ and $x \in \sk$,
\[
E (s, t) ( x ) = \left\{
\begin{array}{l@{\quad}l}
1, & \text{if there exists } a \in \ag \text{ such that } x = g(a) \text{ and } (s, t) \in R(a) ,\\
0, & \text{otherwise}.
\end{array}
\right.
\]
\end{itemize}
Under this construction, $C(a) \subseteq E(s, t)$ iff $(s, t) \in R(a)$ holds for all $a \in \ag$ and $s, t \in W$. An induction on $\phi$ then yields $V_N (s, \phi) = V_M (s, \phi)$ for all $s \in W$.
\end{proof}

\begin{theorem}
\label{thm:pffc-sc}
The sequent calculus \sysPFFC is sound and complete with respect to \PFFC.
\end{theorem}
\begin{proof}
For every sequent $\Gamma \vdash \Delta$, we have:
$\Gamma \vdash \Delta$ is not valid
$\iff$ there exists a model falsifying $\Gamma \vdash \Delta$
$\iff$ there exists a b.m. model falsifying $\Gamma \vdash \Delta$ (by \cref{lem:trans-v1p})
$\iff$ $\Gamma \vdash \Delta$ is not deducible in \sysPFFC (cf. \cite{Fitting1991}).
\end{proof}

\section{Fully Fuzzy Epistemic Logic Based on Fuzzy Capabilities (\FFFC)}
\label{sec:fffc}

In this section, we introduce \FFFC, a fully fuzzy epistemic logic in which both the truth values of propositions and the state accessibility relations are fuzzy. The signature, language, and foundational conventions of \FFFC are identical to those of \PFFC.

Unlike the partially fuzzy settings of \PFNC and \PFFC, the accessibility relation between states in \FFFC is graded. The degree to which state $t$ is accessible from state $s$ for agent $a$ depends on how well the agent's capability profile $C(a)$ satisfies the similarity condition $E(s, t)$, evaluated via a degree comparison function $\deg$.

\begin{definition}[\FFFC Models]
An \FFFC \emph{model} is a tuple $(W, E, C, \deg, V)$, where:
\begin{itemize}
\item $W$, $E$, $C$, and $V$ are defined as in a \PFFC model (\cref{def:pffc-model});
\item $\deg: \fs \times \fs \to \float$ is a comparison function assigning a scalar degree in $\float$ to each pair of fuzzy sets, measuring the degree to which the first fuzzy set is contained in (or dominated by) the second.
\qed
\end{itemize}
\end{definition}

A natural choice for the comparison function $\deg: \fs \times \fs \to \float$ is the standard degree of fuzzy subsethood (inclusion) defined via residuated implication:
\[
\deg(f_1, f_2) = \min_{x \in \sk} \big( f_1(x) \imp f_2(x) \big).
\]
Under this definition, $\deg(f_1, f_2) = 1$ if and only if $f_1 \subseteq f_2$ in the sense of \PFFC (that is, $f_1(x) \le f_2(x)$ for all $x \in \sk$). When $f_1 \not\subseteq f_2$, the value $\deg(f_1, f_2) \in \float$ reflects the degree to which the capability requirement is satisfied across all skills in $\sk$.

\begin{definition}[Truth Values in \FFFC]
\label{def:tv-fffc}
Given a model $M = (W, E, C, \deg, V)$, a state $s \in W$, and a formula $\phi$, the \emph{truth value} of $\phi$ at state $s$ in $M$, denoted $V_M (s, \phi)$, is defined as in \cref{def:tv} for atomic propositions, constants, and boolean connectives. For knowledge operators, following \cite{Fitting1991}, $V_M (s, \Box_a \psi)$ is evaluated as:

\smallskip
\hfill
$V_M (s, \Box_a \psi) = \min \{ \deg( C(a), E(s, t) ) \imp V_M (t, \psi) \mid t \in W \}$.
\hfill
\qed
\end{definition}

\subsection{Sequent Calculus \sysFFFC}
The sequent calculus \sysFFFC is obtained by modifying \sysPFFC: we replace the Rule of Binary Necessitation with the Rule of Implicational Necessitation \cite{Fitting1991}:
\[
\frac
{ \vdash ( (r_1 \ra \phi_1) \wedge \cdots \wedge (r_n \ra \phi_n) ) \ra (r \ra \psi) }
{ \vdash ( (r_1 \ra \Box_a \phi_1) \wedge \cdots \wedge (r_n \ra \Box_a \phi_n) ) \ra (r \ra \Box_a \psi) }
\]
Note that \sysFFFC corresponds to a multi-agent extension of the sequent calculus for Version II Fitting-style many-valued modal logic \cite{Fitting1991}.

\subsection{Soundness and Completeness}

To establish soundness and completeness, we recall the notion of an \emph{implicational modal model} (\emph{i.m.\ model}) \cite{Fitting1991}. An i.m.\ model is a triple $N = (W, R, V)$, where $W$ is a non-empty set of states, $R: \ag \to (W \times W \to \float)$ assigns a fuzzy accessibility relation on $W$ to each agent, and $V: W \times \prop \to \float$ is a valuation function.

In an i.m.\ model $N$, modal formulas are evaluated via:
\[
V_N (s, \Box_a \phi) = \min \{  R(a)(s, t) \imp V_N (t, \phi) \mid t \in W \}.
\]

The following are the \FFFC counterparts of \cref{lem:trans-v1p} and \cref{thm:pffc-sc}.

\begin{lemma}[Forward and Backward Translations]
\label{lem:trans-v2}
The following hold:
\begin{enumerate}
\item For every \FFFC model $M = (W, E, C, \deg, V)$, there exists an i.m. model $N = (W, R, V)$ such that for all states $s \in W$ and formulas $\phi$, $V_M (s, \phi) = V_N (s, \phi)$;
\item For every i.m. model $N = (W, R, V)$, there exists an \FFFC model $M = (W, E, C, \deg, V)$ such that for all states $s \in W$ and formulas $\phi$, $V_N (s, \phi) = V_M (s, \phi)$.
\end{enumerate}
\end{lemma}
\begin{proof}
1. Given an \FFFC model $M = (W, E, C, \deg, V)$, define an i.m. model $N = (W, R, V)$ with the same state space $W$ and valuation $V$ by setting $R(a)(s, t) = \deg( C(a) , E(s, t) )$ for all $a \in \ag$ and $s, t \in W$. It can then be verified that for all $s \in W$, $a \in \ag$, and formulas $\phi$:
\[
\begin{array}{l}
\min \{ \deg( C(a), E(s, t) ) \imp V_M (t, \phi) \mid t \in W\} = \;  \min \big\{ (R(a)(s, t) \imp V_M (t, \phi)) \mid t \in W \big\} .
\end{array}
\]
The statement can then be proved inductively similar to the proof of \cref{lem:trans}.

2. Since $| \ag | < | \sk |$, there exists an injection $g : \ag \to \sk$. Given an i.m. model $N = (W, R, V)$, we construct an \FFFC model $M = (W, E, C, \deg, V)$ over the same $W$ and $V$ as follows:
\begin{itemize}
\item For each $a \in \ag$, define $C(a) = f_a \in \fs$ by:
$
f_a ( x ) = \left\{
\begin{array}{l@{\quad}l}
1, & \text{if } x = g(a),\\
0, & \text{otherwise}.
\end{array}
\right.
$

\item For all $s, t \in W$, define $E(s, t) = f_{s,t} \in \fs$ by:
\[
f_{s, t} ( x ) = \left\{
\begin{array}{l@{\quad}l}
R(a)(s, t), & x = g(a) \text{ for some } a \in \ag,\\
0, & \text{otherwise}.
\end{array}
\right.
\]
Because $g$ is injective, the agent $a \in \ag$ satisfying $x = g(a)$ is uniquely determined, ensuring that $f_{s,t}$ is well-defined.

\item For all $f_1 ,f_2 \in \fs$, define $\deg (f_1, f_2) \in \float$ by:
\[
\deg (f_1, f_2) = \left\{
\begin{array}{l@{\quad}l}
f_2(x), & \text{if there exists a unique } x \in \sk \text{ such that } f_1(x) \neq 0,\\
0, & \text{otherwise}.
\end{array}
\right.
\]
\end{itemize}

For each agent $a \in \ag$, the function $C(a) = f_a$ is non-zero exclusively at $x = g(a)$, which is unique in $\sk$. Hence, for all $a \in \ag$ and $s, t \in W$,
$\deg( C(a), E(s, t) ) = R(a)(s, t)$.
Thus, for any state $s \in W$, agent $a \in \ag$, and formula $\phi$:
\[
\begin{array}{l}
\min \{ \deg( C(a), E(s, t) ) \imp V_M (t, \phi) \mid t \in W\}  =  \min \big\{ (R(a)(s, t) \imp V_M (t, \phi)) \mid t \in W \big\} .
\end{array}
\]

By structural induction, $V_N (s, \phi) = V_M (s, \phi)$ holds for all $s \in W$ and formula $\phi$.
\end{proof}

\begin{theorem}
\sysFFFC is sound and complete with respect to \FFFC.
\end{theorem}
\begin{proof}
For every sequent $\Gamma \vdash \Delta$, we have:
$\Gamma \vdash \Delta$ is not \FFFC-valid
$\iff$ there exists an \FFFC model falsifying $\Gamma \vdash \Delta$
$\iff$ there exists an i.m. model falsifying $\Gamma \vdash \Delta$ (by \cref{lem:trans-v2})
$\iff$ $\Gamma \vdash \Delta$ is not provable in \sysFFFC (cf.~\cite{Fitting1991}).
\end{proof}

\section{Fuzzy Rough Sets as an Application}
\label{sec:rough}

Fuzzy rough set theory has attracted significant attention since its inception in the 1990s \cite{DP1990}, both theoretically and in practical applications (e.g., \cite{RK2002,CCK2007,CCR2008}). A wide variety of approaches have been developed to extend classical rough sets to fuzzy environments (cf. \cite{MNATBI2017} for a comprehensive survey).

In this section, we illustrate how our proposed logics---specifically \PFFC and \FFFC---provide natural and expressive formal frameworks for reasoning about fuzzy rough datasets.

In \cite{LW2025}, a fuzzy approximation space was translated into a weighted epistemic model with a crisp valuation function via thresholding. Here, we show that our frameworks \PFFC and \FFFC naturally capture fuzzy rough approximations directly, preserving granular, fuzzy truth values without requiring crisp bivalent reduction.

Adapted from the dataset in \cite{LW2025}, consider a fuzzy approximation space $\KB = (W, \sigma_1, \sigma_2, \sigma_3)$ over a set of five restaurants $W = \{ s_1, s_2, s_3, s_4, s_5 \}$. The three attributes represent price level ($\sigma_1$), cuisine ($\sigma_2$), and ambiance ($\sigma_3$), respectively. The pairwise fuzzy similarity matrices for each attribute are displayed in \cref{tbl:fuzzy-KB}. Furthermore, let $p$ be an atom (e.g., ``the restaurant is highly recommended''), whose truth values across states are listed in \cref{tbl:val}.

To formalize this scenario within our framework, we specify:
\begin{itemize}
\item The set of agents as $\ag = \{a, b\}$;
\item The set of epistemic skills as $\sk = \{ \sigma_1, \sigma_2, \sigma_3 \}$.
\end{itemize}
This induces an \PFFC model $M = (W, E, C, V)$, where:
\begin{itemize}
\item The edge function $E : W \times W \to (\sk \to \float)$ assigns $E(s, t)(\sigma_k) = \sigma_k(s, t)$ for all $s, t \in W$ and $k \in \{1, 2, 3\}$ (\cref{tbl:fuzzy-KB});
\item The capability function $C: \ag \to (\sk \to \float)$ specifies each agent's skill threshold (\cref{tbl:capability}). Together with $E$, this induces a crisp accessibility relation $R(g)$ for each agent $g \in \ag$, defined by $(s, t) \in R(g) \iff C(g) \subseteq E(s, t)$, where $C(g) \subseteq E(s, t)$ means $C(g)(x) \le E(s, t)(x)$ for all $x \in \sk$. The relation $R(a)$ is detailed in \cref{tbl:rel} (we omit $R(b)$ for brevity);
\item The valuation function $V : W \times \prop \to \float$ assigns values to $p$ (\cref{tbl:val}), omitting other atomic propositions for simplicity.
\end{itemize}

In \PFFC, we can compute the truth values of epistemic formulas such as $\Box_a p$ and $\Box_b p$ (as well as more complex formulas), which represent each agent's degree of knowledge regarding $p$. By the semantics of \PFFC, for any agent $g \in \ag$:
\[
\begin{array}{lll}
V_M (s, \Box_g p) & = & \min \{ V_M (t, p) \mid t \in W \text{ and } C(g) \subseteq E(s, t) \} \\
& = & \min \{ V (t, p) \mid t \in W \text{ and } (s, t) \in R(g) \}. \\
\end{array}
\]
The truth values for $\Box_a p$ and $\Box_b p$ across all states are presented in \cref{tbl:val-box}.

\begin{table}
\caption{Fuzzy similarity matrices for attributes $\sigma_1$, $\sigma_2$, and $\sigma_3$ in $\KB$.}
\label{tbl:fuzzy-KB}
\centering
\vspace{-1ex}
\scalebox{1}[1]{\begin{tblr}{%
	hline{2},
	vline{2},
	colsep = 1.8pt,
	rowsep = 0pt,
	rows = {1em, c},
	row{1} = {1em},
	cells = {font = \fontsize{8pt}{10pt}\selectfont},
}
$\sigma_1$ & $s_1$ & $s_2$ & $s_3$ & $s_4$ & $s_5$\\
$s_1$ & 1.00 & 0.14 & 0.14 & 0.14 & 1.00 \\
$s_2$ & 0.14 & 1.00 & 0.00 & 1.00 & 0.14 \\
$s_3$ & 0.14 & 0.00 & 1.00 & 0.00 & 0.14 \\
$s_4$ & 0.14 & 1.00 & 0.00 & 1.00 & 0.14 \\
$s_5$ & 1.00 & 0.14 & 0.14 & 0.14 & 1.00 \\
\end{tblr}}
\quad
\scalebox{1}[1]{\begin{tblr}{%
	hline{2},
	vline{2},
	colsep = 1.8pt,
	rowsep = 0pt,
	rows = {1em, c},
	row{1} = {1em},
	cells = {font = \fontsize{8pt}{10pt}\selectfont},
}
$\sigma_2$ & $s_1$ & $s_2$ & $s_3$ & $s_4$ & $s_5$\\
$s_1$ & 1.00 & 0.61 & 0.14 & 0.01 & 0.00 \\
$s_2$ & 0.61 & 1.00 & 0.61 & 0.14 & 0.01 \\
$s_3$ & 0.14 & 0.61 & 1.00 & 0.61 & 0.14 \\
$s_4$ & 0.01 & 0.14 & 0.61 & 1.00 & 0.61 \\
$s_5$ & 0.00 & 0.01 & 0.14 & 0.61 & 1.00 \\
\end{tblr}}
\quad
\scalebox{1}[1]{\begin{tblr}{%
	hline{2},
	vline{2},
	colsep = 1.8pt,
	rowsep = 0pt,
	rows = {1em, c},
	row{1} = {1em},
	cells = {font = \fontsize{8pt}{10pt}\selectfont},
}
$\sigma_3$ & $s_1$ & $s_2$ & $s_3$ & $s_4$ & $s_5$\\
$s_1$ & 1.00 & 0.14 & 0.02 & 0.14 & 0.14 \\
$s_2$ & 0.14 & 1.00 & 0.14 & 0.02 & 1.00 \\
$s_3$ & 0.02 & 0.14 & 1.00 & 0.00 & 0.14 \\
$s_4$ & 0.14 & 0.02 & 0.00 & 1.00 & 0.02 \\
$s_5$ & 0.14 & 1.00 & 0.14 & 0.02 & 1.00
\end{tblr}}
\end{table}

\begin{table}
\caption{Valuation, agent capabilities, induced accessibility relation for agent $a$, and evaluated knowledge truth values in \PFFC (the relation $R (b)$ is omitted for brevity).}
\label{tbl:pffc-details}
\centering
\vspace{-1ex}
\begin{subtable}[b]{.2\textwidth}
\centering
\begin{tblr}{%
	hline{2},
	vline{2},
	colsep = 5pt,
	rowsep = 0pt,
	rows = {1em, c},
	row{1} = {font = \bfseries\sffamily},
	cells = {font = \fontsize{8pt}{10pt}\selectfont},
}
$V$ 		& $p$ \\
$s_1$ 	& 0.85 \\
$s_2$ 	& 0.75 \\
$s_3$ 	& 0.40 \\
$s_4$ 	& 0.95 \\
$s_5$ 	& 0.60 \\
\end{tblr}
\caption{Valuation $V$}
\label{tbl:val}
\end{subtable}
\begin{subtable}[b]{.2\textwidth}
\centering
\begin{tblr}{%
	hline{2},
	vline{2} = {1-3}{},
	colsep = 3pt,
	rowsep = 0pt,
	rows = {1em, c},
	row{1} = {font = \bfseries\sffamily},
	cells = {font = \fontsize{8pt}{10pt}\selectfont},
}
$C$ & $\sigma_1$ & $\sigma_2$ & $\sigma_3$\\
$a$ & 0.10 & 0.12 & 0.02 \\
$b$ & 0.06 & 0.01 & 0.10 \\
\\
\\
\\
\end{tblr}
\caption{Capabilities $C$}
\label{tbl:capability}
\end{subtable}
\begin{subtable}[b]{.25\textwidth}
\centering
\begin{tblr}{%
	hline{2},
	vline{2},
	colsep = 2pt,
	rowsep = 0pt,
	rows = {1em, c},
	row{1} = {font = \bfseries\sffamily},
	cells = {font = \fontsize{8pt}{10pt}\selectfont},
}
$R(a)$ & $s_1$ & $s_2$ & $s_3$ & $s_4$ & $s_5$\\
$s_1$ & 1 & 1 & 1 & 0 & 0 \\
$s_2$ & 1 & 1 & 0 & 1 & 0 \\
$s_3$ & 1 & 0 & 1 & 0 & 1 \\
$s_4$ & 0 & 1 & 0 & 1 & 1 \\
$s_5$ & 0 & 0 & 1 & 1 & 1
\end{tblr}
\caption{Accessibility $R(a)$}
\label{tbl:rel}
\end{subtable}
\begin{subtable}[b]{.2\textwidth}
\centering
\begin{tblr}{%
	hline{2},
	vline{2},
	colsep = 5pt,
	rowsep = 0pt,
	rows = {1em, c},
	row{1} = {font = \bfseries\sffamily},
	cells = {font = \fontsize{8pt}{10pt}\selectfont},
}
$V_M$	& $\Box_a p$ & $\Box_b p$\\
$s_1$	& 0.40 & 0.75 \\
$s_2$	& 0.75 & 0.60 \\
$s_3$	& 0.40 & 0.40 \\
$s_4$	& 0.60 & 0.85 \\
$s_5$	& 0.40 & 0.40 \\
\end{tblr}
\caption{Truth values}
\label{tbl:val-box}
\end{subtable}
\end{table}

In the fully fuzzy logic \FFFC, accessibility itself becomes a matter of degree rather than a crisp binary condition. Under the semantics of \FFFC (\cref{def:tv-fffc}), the degree of state accessibility from $s$ to $t$ for agent $g$ is given by $\deg(C(g), E(s, t))$, where $\deg : \fs \times \fs \to \float$ measures the extent to which agent $g$'s capabilities are satisfied by the state similarity profile. Following Fitting's framework \cite{Fitting1991}, the truth value of an epistemic formula $\Box_g \phi$ is obtained via residuated implication:
\[
V_M(s, \Box_g \phi) = \min \{ \deg(C(g), E(s, t)) \imp V_M(t, \phi) \mid t \in W \}.
\]
Here, each residuated implication evaluates agent $g$'s degree of knowledge of $\phi$ at state $t$, with the overall truth value determined by the infimum across all possible states.

\section{Conclusion}
\label{sec:conc}

In this paper, we introduced a framework of fuzzy epistemic logics that systematically integrates Fitting-style many-valued modal logic with recent developments in weighted epistemic logic. By defining the accessibility relation through the interaction between state similarity and an agent's discernibility capabilities, this framework explicitly models both vagueness (the absence of sharp truth boundaries) and uncertainty (an agent's lack of knowledge regarding truth values). We examined three distinct variants---\PFNC, \PFFC, and \FFFC---categorized by whether the accessibility relation is crisp or fuzzy, and whether epistemic capabilities are represented using numerical values or fuzzy skill sets. For each logic, we established a sound and complete Gentzen-style sequent calculus. Furthermore, we showed that our semantic framework naturally captures fuzzy rough approximations without requiring a thresholded crisp bivalent reduction.

There are several promising directions for future work. First, while we utilized the standard minimum t-norm in this paper to establish the interpretation of implication and modality, we aim to explore other concepts of t-norms, such as the product t-norm and {\L}ukasiewicz t-norm. This exploration will help generalize our framework to better suit various practical applications in fuzzy rough set theory.
Second, we intend to formally characterize the structural criteria and frame conditions for state similarity. Studying how standard relational constraints---such as positivity, symmetry, or sharp triangularity---interact with the underlying sequent calculi will yield a deeper understanding of the framework's semantic machinery.
Third, studying the computational complexity of the satisfiability and model-checking problems for these logics remains a vital next step to assess their algorithmic feasibility.
Finally, we plan to apply these fuzzy epistemic systems to the logical analysis of social networks. Specifically, our graded accessibility models help investigate social network representation and reasoning based on uncertainty, addressing how information flows and multi-agent interactions unfold in environments lacking sharp truth boundaries.
\bibliographystyle{eptcs}
\bibliography{main}

\end{document}